\documentclass[letterpaper,twocolumn,10pt]{article}
\usepackage{usenix}

\usepackage{tikz}
\usepackage{amsmath}

\usepackage{filecontents}

\newcommand{\code}[1]{{\fontsize{9.5pt}{11.5pt}\selectfont\texttt{\seqsplit{#1}}}}

\newcommand{\msg}[1]{{\fontsize{9.5pt}{11.5pt}\selectfont\texttt{{#1}}}}

\newcommand{\name}[1]{{\fontsize{9.5pt}{11.5pt}\selectfont\texttt{#1}}}

\newcommand{\keyword}[1]{{\fontsize{9.5pt}{11.5pt}\selectfont\texttt{{#1}}}}

\newcommand{\PP}[1]{\smallskip\noindent\textbf{#1}}

\usepackage{xcolor}

\usepackage{xcolor}    
\usepackage{colortbl}  
\usepackage{soul}      
\usepackage{booktabs}  
\usepackage{makecell}  
\usepackage{tabularx}  
\usepackage{amsmath}   
\usepackage{graphicx}  
\usepackage{zi4} 
\usepackage{enumitem} 

\usepackage{hyperref}
\hypersetup{
    colorlinks=false,
    pdfborder={0 0 0},
}
\usepackage{seqsplit} 
\usepackage{multirow}

\begin{document}

\date{}

\title{\Large \bf Beyond the Trust Boundary:\\A Large-Scale Security Measurement of gRPC Deployments in the Wild}

\author{
    {\rm Simge Tekin\textsuperscript{1}},
    {\rm Stijn Pletinckx\textsuperscript{2}},
    {\rm Yonghwi Kwon\textsuperscript{1}},
    {\rm Tudor Dumitras\textsuperscript{1}}\\
    \textsuperscript{1}University of Maryland, College Park\\
    \textsuperscript{2}University of California, Santa Barbara
}

\maketitle

\begin{abstract}

gRPC has become a core communication framework for cloud applications, including orchestration systems, databases, AI inference services, and network-management software. Many of these systems expose backend gRPC APIs intended only for trusted services or administrators, relying on trusted-network deployment assumptions or optional authentication mechanisms. When these trust assumptions fail, Internet-reachable deployments expose sensitive functionality and data to arbitrary clients.

In this paper, we present the first Internet-scale measurement study of the security posture of gRPC endpoints.
We develop a non-intrusive measurement pipeline that identifies exposed functionality and assesses the authentication mechanisms protecting gRPC services.
By scanning the full public IPv4 address space, we identify over 1.16 million Internet-reachable gRPC endpoints.
Of the 14,050 endpoints whose APIs we enumerate, we match at least one service on 8,344 to a known
application or API. We further assess 3,953 of these endpoints
across 14 private-intended applications using application-specific
authentication probes. Despite exposing critical functionality,
including database operations, network configuration, and credential
management, 83.8\% of these endpoints are reachable over plaintext,
and 1,171 (29.6\%) accept the selected probe without credentials.

Our findings reveal a critical gap between the documented security assumptions of backend gRPC applications and their real-world deployment.
Although application documentation commonly recommends or requires authentication and encryption, we find that both are frequently disabled by default, leaving security dependent on system administrators' proactive actions.
We responsibly disclosed our findings to all affected parties and helped secure them.

\end{abstract}

\section{Introduction}

Modern cloud applications are often composed of independently deployed microservices that communicate to coordinate their functionality. Remote Procedure Call (RPC) abstractions support this model by allowing one service to invoke a function exposed by another as if it were a local call~\cite{birrell1984rpc}. Introduced by Google in 2015 as a high-performance RPC framework, gRPC facilitates such communication through HTTP/2 transport, bidirectional streaming, and compact binary serialization.
Today, gRPC is a widely adopted framework for inter-service communication in cloud environments~\cite{grpc-about}, with applications ranging from messaging and workflow orchestration to AI inference and network management.

In practice, services using gRPC are often internal services, commonly deployed within restricted network environments where operators may treat network placement as a proxy for client trust. Unfortunately, this assumption is fragile in modern cloud environments, where services span multiple containers, hosts, virtual networks, and reverse proxies. A permissive firewall rule, a misconfigured proxy, or an exposed container port can make an internal gRPC interface reachable beyond its intended trust boundary. Prior Internet-scale studies have repeatedly documented such failures, including publicly exposed container components and proxy misconfigurations that enable access-control bypasses~\cite{pletinckx2025proxy,choi2024containers}.

While gRPC natively supports security mechanisms beyond network placement (e.g., TLS for transport encryption and server authentication, mTLS for client authentication, and metadata-based call credentials that can be validated through server-side interceptors), applications built on gRPC often do not utilize these protections. For example, \name{NVIDIA Riva}, which exposes AI-inference services through a gRPC API, added support for mTLS client verification only after the disclosure of access-control vulnerabilities~\cite{nvidia-riva-vulnerability,nvidia-riva-security,nvd-cve-2025-23243,nvd-cve-2025-23242}. 
Unfortunately, many applications provide security mechanisms as optional, shifting responsibility to operators to enable them explicitly, even when handling security-sensitive tasks.

Despite these risks and their importance, the prevalence and security posture of Internet-reachable gRPC services remain underexplored.
To measure this ecosystem, we encounter three challenges. First, we must distinguish gRPC semantics from generic HTTP/2 behavior without intrusively interacting with remote services. Second, we must determine whether an exposed API is intended for public access or restricted to trusted components. Third, even for a private-intended API, reachability alone does not reveal whether a particular deployment enforces authentication on its functional RPCs.

We address the first challenge by probing the standardized, read-only Server Reflection RPC and validating gRPC-specific response semantics, which remain observable even when the endpoint does not support Reflection. To address the second challenge, we fingerprint the enumerated APIs to specific applications using public Protocol Buffer definitions and classify these applications as public or private-intended based on their official documentation.
Lastly, we address the third challenge by reproducing application deployments and deriving low-impact, application-specific probes that test whether functional RPCs enforce authentication.

We reveal substantial exposure. First, we identify 1,161,860 endpoints showing gRPC semantics across eight ports on the public IPv4 address space, of which 64.5\% are reachable over plaintext. Second, we enumerate the API surfaces of 14,050 endpoints using Server Reflection. Of these, we fingerprint at least one exposed service on 8,344 endpoints (59.39\%), associating them with one of 38 known applications and APIs in our fingerprint database. Third, focusing on 3,953 endpoints whose reflected APIs fully match one of 14 private-intended applications, we find that 1,171 (29.6\%) accept at least one unauthenticated RPC that requires credentials in a secure reference deployment, while 83.8\% of these endpoints are reachable over plaintext. 
We also find that these deployment configurations closely resemble their defaults.
 Application-specific scans further identify 2,021 \name{Temporal} and 833 \name{etcd} endpoints exhibiting behavior consistent with unauthenticated access. Overall, we responsibly disclosed exposures affecting 3,783 unique hosts by sending 733 disclosure notifications. 31 organizations already confirmed the reported exposures.

In summary, we make the following contributions:

\begin{itemize}[nosep]
\item We present the \emph{first} Internet-scale measurement of exposed gRPC services by developing a non-intrusive pipeline for discovering endpoints and their APIs.

\item We construct a dataset of 38 commonly deployed gRPC APIs from public Protocol Buffer definitions, using it to fingerprint endpoints and distinguish intentionally public-serving APIs from private-intended services.

\item We develop low-impact, application-specific probes for measuring authentication enforcement, and make an observation of a potential association between insecure deployments and application defaults.

\item We demonstrate that applications can be fingerprinted and invoked even when their APIs cannot be enumerated via Server Reflection. Our case study also illustrates how a public-facing insecure gRPC deployment can lead to unauthorized access to a backend system.

\item We responsibly disclose all affected endpoints identified by our study, and help them secure the services.

\end{itemize}

\section{Background}
\label{sec:background}

\subsection{Remote Procedure Call (RPC) and gRPC}

A Remote Procedure Call (RPC)~\cite{birrell1984rpc} allows a client application to invoke a function on a remote server through an interface resembling a local function call, abstracting the underlying network communication and serialization.

gRPC is an open-source RPC framework originally developed by Google in 2015~\cite{grpc-about}. It is designed for high performance communication between services over HTTP/2, which provides multiplexed communication and bidirectional streaming. It uses Protocol Buffers (Protobuf)~\cite{protobuf-overview} to define service interfaces and serialize structured messages in a compact binary format.

\PP{Services and Methods.}
 A gRPC API is organized into \emph{services}, each exposing remotely callable \emph{methods} (RPCs) with defined request and response message types. For example:

\vspace{-0.5em}
{\small
\begin{verbatim}
service KeyValue {
  rpc Get(GetRequest) returns (GetResponse);
  rpc Put(PutRequest) returns (PutResponse);
}
\end{verbatim}
}
\vspace{-0.5em}

These services, RPCs, and  message types are declared in Protocol Buffer and used to generate client and server code. 

\PP{RPC Invocation.}
gRPC maps each RPC invocation to an HTTP/2 \texttt{POST} request. The `\code{:path}' pseudo-header identifies the target method using the form
`\code{/package.Service/Method}', while headers such as
`\msg{content-type: application/grpc}' identify the gRPC protocol. The request body contains a framed, Protobuf-encoded message. Additional metadata including authentication credentials can be carried in HTTP/2 headers. The server's response includes a gRPC status code indicating the outcome of the invocation.

\subsection{Server Reflection and API Discovery}

A gRPC client requires the \emph{Protobuf definitions} to know which services and methods a server exposes and how to construct RPC requests. 
Due to the inconvenience of distributing the Protobuf definitions, the gRPC ecosystem provides the optional Server Reflection capability~\cite{grpc-reflection} which 
allows servers to dynamically describe their services, methods, and message structures at runtime.

When Server Reflection is enabled, a client can invoke `\code{grpc.reflection.v1.ServerReflection/ServerReflectionInfo}' to enumerate registered services and retrieve their associated Protobuf file descriptors, enabling the client to discover the API surface and construct well-formed requests without possessing the corresponding \msg{.proto} files beforehand.

Security guidance generally recommends keeping Server Reflection disabled in production because it simplifies API reconnaissance~\cite{grpc-reflection}. However, many applications expose programmatic gRPC APIs, such as messaging and workflow-orchestration APIs, for which customers are expected to develop their own clients. To facilitate client integration, many widely deployed applications ship their container images and upstream distributions with Server Reflection enabled.

\section{Motivation}
\PP{Deployment Model.} gRPC is widely used as a communication layer for distributed services, including popular security-sensitive applications for AI inference (e.g., \name{NVIDIA Riva}), workflow orchestration (e.g., \name{Temporal}), network and device management (e.g., \name{ChirpStack}), messaging infrastructure (e.g., \name{Apache RocketMQ}), and key-value storage (e.g., \name{etcd}). These APIs are often intended to be consumed by trusted peer services or administrators rather than arbitrary users, leading to a trust-boundary concern: operators may rely on network isolation for security. 

However, maintaining this boundary becomes challenging as deployments grow more complex and span containers, hosts, virtual networks, and proxies. Consequently, a routing, firewall, port-mapping, or proxy misconfiguration can inadvertently expose an internal gRPC interface.

\PP{Default Configurations.}
While many gRPC applications support authentication and transport encryption, we find that numerous applications only \emph{recommend} these protections without enabling them in their default configurations, often framing them as necessary primarily when a service is exposed beyond a trusted network~\cite{etcd-transport-security,temporal-security-features,rocketmq-security}.
In practice, it delegates the problem to a system administrator's proactive actions to properly configure and maintain these features.

\subsection{Problem Statement}
Reliance on network isolation and opt-in security protections can leave an internal gRPC service reachable by unintended clients without authentication, transport encryption, or both, when the boundary fails. As these services are often interdependent, unauthorized access to one component can affect its dependents, leading to catastrophic impact. For example, according to Atos~\cite{atos-apisix}, attackers inject malicious configurations into an Internet-exposed, unauthenticated \name{etcd} store backing \name{Apache APISIX}, which trusts and processes these malicious configurations, allowing the deployment of cryptominers and remote-access tooling.

Despite these risks, it remains unclear how often such exposure occurs, which applications are affected, and what functionality becomes reachable. We therefore investigate the security posture of Internet-reachable gRPC endpoints through three research questions:

\begin{itemize}[leftmargin=3em, nosep]

    \item[\textbf{RQ1.}] How prevalent are Internet-reachable gRPC services, and what applications/functionality do they expose?

  \item[\textbf{RQ2.}] To what extent do identifiable, private-intended gRPC endpoints permit unauthenticated invocation of RPCs that require credentials in secured configurations?

    \item[\textbf{RQ3.}] How do applications' documented security defaults and deployment assumptions relate to the transport protection and authentication deployment in the wild?
    
\end{itemize}

\subsection{Threat Model}
In this paper, we assume an attacker with network connectivity to an Internet-reachable gRPC endpoint, either directly or through an intermediary proxy.
The attacker has no prior knowledge of the deployment and possesses no valid credentials, API tokens, or client certificates.
The attacker can fingerprint the deployed application using publicly observable API characteristics (e.g., Server Reflection metadata or a valid response to a well-formed product-specific RPC request) and obtain the corresponding publicly available Protocol Buffer definitions, enabling them to construct well-formed, application-specific RPC requests.

We assume that gRPC endpoints may either miss encryption (e.g., mTLS) or authentication (e.g., tokens).
For unencrypted endpoints, the attacker may intercept all traffic to-and-from the endpoint and extract critical information from the data, such as login credentials, infrastructure reconnaissance, or PII, via requests like \code{Login()} and \code{GetUserProfile()}.
For unauthenticated endpoints, the attacker may interact with the endpoint and call gRPC methods to extract user data, forge operations and system processes, or change/disable network configurations through methods like \code{GetBillingDetails()}, \code{CreateUser()}, and \code{DeleteDatabase()}.
Note that the former case--credential leaks from unencrypted endpoints--can also lead to undesirable access through the leaked credentials.

\section{Methodology}

\label{sec:scanning}

\subsection{Data Collection}
\label{data_collection}

\PP{Internet-wide Host Discovery.}
To discover active targets, we use ZMap~\cite{durumeric2013zmap}\footnote{It conducts high-speed, stateless discovery by transmitting TCP SYN probes and logging incoming SYN-ACK responses, allowing us to efficiently enumerate responsive endpoints without establishing full TCP connections.} to scan the entire public IPv4 address space, identifying hosts listening on ports commonly associated with gRPC services and related proxy deployments.

Our target ports include the default and commonly used gRPC ports (50051 and 50052), the standard HTTP and HTTPS ports (80 and 443), and widely used alternative HTTP(S) service ports (8080, 8081, 8443, and 9090), which frequently expose gRPC services over HTTP/2.

\PP{gRPC Validation and Service Enumeration.}
\label{gRPC_validation}
To validate whether a responsive endpoint implements gRPC, rather than an arbitrary HTTP/2 service, and to enumerate exposed APIs when possible, we extend the Layer 7 scanner ZGrab~\cite{zgrab2,durumeric2015censys} with a gRPC over HTTP/2 probing module. Our ZGrab module attempts to establish an HTTP/2 session and then issues standardized ServerReflection (i.e., `\code{grpc.reflection.v1.ServerReflection/ServerReflectionInfo}' and the \msg{v1alpha} variant where applicable) requests.

According to the official gRPC over HTTP/2 specification~\cite{grpc-http2-protocol}, any network-reachable server implementing the gRPC over HTTP/2 protocol must respond to HTTP/2 requests using valid gRPC wire framing with an HTTP status code of \msg{200 (OK)}, a \msg{content-type} header starting with \code{application/grpc}, and a \msg{grpc-status} code in the trailers (or a trailers-only header block). Importantly, these protocol-level characteristics are present regardless of whether the requested RPC method \code{ServerReflectionInfo} exists or whether \code{ServerReflection} is registered or enabled on the target host. Consequently, they enable us to reliably distinguish gRPC-speaking endpoints from arbitrary HTTP/2 services, even when \code{ServerReflection} is unavailable.

If a \code{ServerReflectionInfo} call succeeds (i.e., the server returns `\msg{grpc-status: 0  (OK)}' and provides a non-empty service list), we subsequently issue \code{ServerReflectionInfo} with \code{FileContainingSymbol} input message, for each service to retrieve the corresponding Protocol Buffer file descriptors, which allow us to enumerate the RPC methods defined by each service. We subsequently use them to fingerprint APIs.

For each target port, we conduct two independent scans. We first probe the endpoint over plaintext HTTP/2, and then separately over HTTP/2 with TLS.
As our goal is only to identify and characterize reachable gRPC services, we do not require successful certificate validation during the TLS scan.

\subsection{Application Fingerprinting}
\begin{figure}[t]
    \centering
    \includegraphics[width=1\columnwidth]{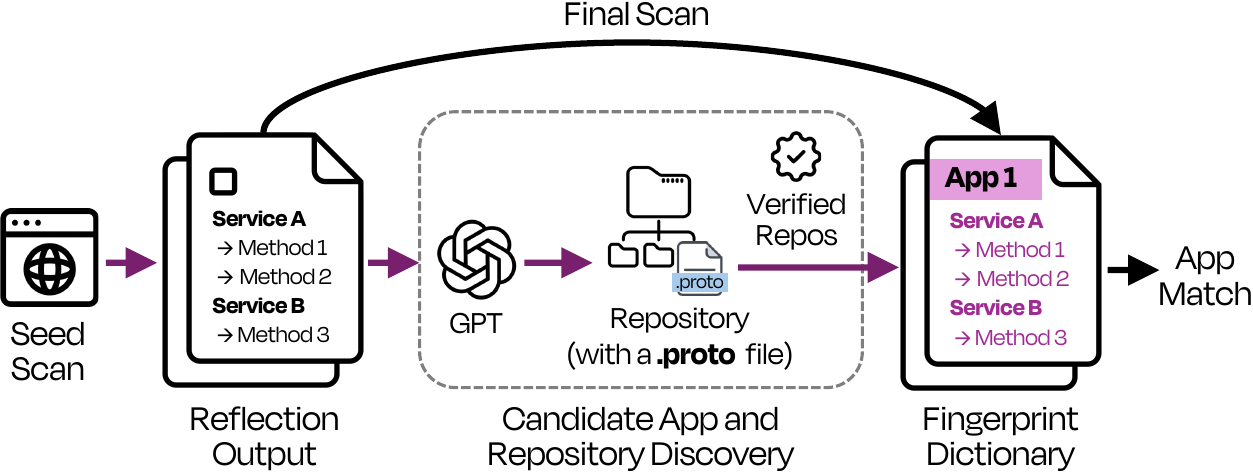}
    \caption{Overview of our application fingerprinting pipeline.}
    \label{fig:fingerprinting-pipeline}
\end{figure}

Our objective is to map each reflected API surface to its corresponding software implementation.
To do this, we develop our fingerprinting pipeline as shown in Figure~\ref{fig:fingerprinting-pipeline}.

\PP{Seed Scan.}
To bootstrap our fingerprinting dataset, we conduct a preliminary Internet-wide scan over the target ports described in Section~\ref{data_collection}, except for TLS on port 443. 
9,060 successful Server Reflection outputs are obtained, containing the services and RPCs exposed by reachable endpoints (IP--port pairs).
These outputs are used solely to identify candidate applications and construct our fingerprint database; the preliminary scan is not included in our measurement results.

\PP{Fingerprint Dataset Construction.}
GPT-5 is used to assist in identifying candidate implementations and repositories from the reflection outputs. Given the services and RPCs exposed by an endpoint, GPT-5 is prompted to identify the likely application and the repository containing its Protocol Buffer definitions, return \msg{unknown} when uncertain, provide supporting evidence, and distinguish standardized APIs (e.g., \code{gNMI} and \code{gNOI}) from product-specific implementations.

GPT-5 proposed 43 candidate repositories. We excluded two repositories containing only generic service definitions, one fork, and two duplicate entries, leaving 38 repositories. These 38 candidate repositories span open-source applications (e.g., \name{Temporal}, \name{RocketMQ}, \name{Bytebase}, and \name{OpenFGA}), blockchain frameworks and SDKs (e.g., \name{Cosmos SDK} and \name{CosmWasm}), commercial Protocol Buffer repositories (e.g., \name{NVIDIA Riva}), standardized APIs (e.g., \name{gNMI} and \name{gNOI}) and their product-specific implementations (e.g., \name{SONiC}). We manually verified each candidate to ensure that the identified Protocol Buffer definitions originated from the repository maintained by the corresponding project or vendor, rather than a fork or a third-party repository. 

For each verified repository, we traverse its Git tags recursively, identify Protocol Buffer (\msg{.proto}) files, and extract service names and their associated RPCs. Processing all available tags captures API changes across releases, enabling us to fingerprint endpoints running both current and historical API versions. Note that GPT-5 is used only to generate candidate repositories; endpoint fingerprinting is performed by the procedure described below.

\PP{Endpoint Fingerprinting.}
For each endpoint in our final measurement, we match every reflected service against our fingerprint dataset using the endpoint's service name and exposed RPC methods. For example, a \name{Temporal} deployment may expose \code{temporal.api.workflowservice.v1.WorkflowService} with RPCs such as \code{StartWorkflowExecution}, \code{GetWorkflowExecutionHistory}, and \code{TerminateWorkflowExecution}; this combination is matched against \name{Temporal}'s fingerprint in our dataset.

We aggregate service-level matches at the endpoint level and define \emph{endpoint coverage} as the fraction of exposed services that match a fingerprint. We retain multiple application and API matches because a single endpoint may expose multiple APIs, as commonly occurs in blockchain ecosystems (e.g., \name{CosmosSDK}, \name{Sei}, \name{CosmWasm}). Overall, our fingerprint database matches at least one exposed service to a known API for 64.48\% of the 9,060 endpoints extracted in our seed scan, while 29.49\% have their entire reflected API surface matched.

\subsection{Private-Intended Deployment Verification}
\label{private-intended-deployment}
There exist gRPC endpoints that are intended to be accessed publicly.
For example, blockchain nodes commonly expose gRPC query services intended for external clients such as wallets and explorers. 
We therefore distinguish such intentionally Internet-facing services from \textbf{\emph{private-intended}} services. 
We use the following criteria for classification.

\subsubsection{Documented Security Model}

For each fingerprinted API, we manually review the application's official documentation, including API references, deployment and security guides, and architecture diagrams.

\begin{itemize}
\item \textbf{Documented Access Restrictions.}
We classify an API as private-intended when these sources indicated that access should be limited to a trusted network or trusted clients, or that additional access controls were necessary before exposure to untrusted networks. For example, \name{RocketMQ} instructs operators to enable ACLs (Access Control Lists) or restrict its components to an intranet, VPC (Virtual Private Cloud), or private network~\cite{rocketmq-security}, while \name{Temporal} warns that its default access-control configuration is unsafe in environments reachable by untrusted clients~\cite{temporal-security-features}. Similarly, \name{Bytebase}, whose gRPC API supports database administration, recommends deployment within a private network or behind an HTTPS reverse proxy when external access is required~\cite{bytebase-external-access,bytebase-network}.
\end{itemize}

\subsubsection{Application Functionality}

APIs are classified as private-intended if their primary functionality indicated that the gRPC interface was intended for trusted operators or internal services rather than arbitrary external clients. We consider the following evidence:

\begin{itemize}
\item \textbf{Control-plane Functionality.}
The application exposing the gRPC API provides administrative, orchestration, telemetry, or device-management capabilities rather than a public, client-facing API. Such interfaces are strictly intended for authenticated operators and internal management infrastructure. For instance, \name{Redpanda} Console manages streaming platforms, \name{ChirpStack} administers IoT networks, and \name{SONiC} exposes \name{gNMI} and \name{gNOI} interfaces for network switch management. Specifically, \name{gNMI} permits configuration retrieval and modification, while \name{gNOI} exposes privileged operational commands, including system reboots and factory resets. Several products in this category also pair web-based administrative dashboards with gRPC APIs that serve as the underlying programmatic management layer.

\item \textbf{Backend Service Role.} The service is designed to be consumed by other backend services or API gateways rather than directly by end-user applications or arbitrary external clients. For example, \name{OpenFGA} and \name{SpiceDB} act as centralized authorization backends. Application services call their gRPC APIs to store authorization relationships and check whether a user or service may access a resource. The application then enforces the decision in the user-facing request path. Thus, these APIs are intended for trusted application components rather than end users or arbitrary external clients.
\end{itemize}

Applying these criteria to the 38  distinct gRPC APIs fingerprinted by
our scanning pipeline, we classify 19 applications and APIs as private-intended. The remaining 19 are excluded from our exposure analysis. 

These mostly include blockchain platforms and frameworks, such as the \name{Cosmos SDK} and \name{Secret Network}, whose gRPC interfaces are intended for external wallets, SDK clients, and backend services; \name{Xray-core} endpoints whose observed gRPC services implement an Internet-facing proxy transport; and user-facing self-hosted applications such as \name{Memos} (a note taking app), which are deployed as web services and support both publicly accessible or explicitly shared content. For these products, public reachability may be intentional.

\subsection{Application-Specific Authentication Verification}
\label{app_specific_auth_verification}

Successful invocation of Server Reflection does not necessarily imply that the application's functional RPCs are invokable without credentials. Applications may enforce authentication and authorization on a per-RPC or per-service basis while leaving the \code{ServerReflectionInfo} RPC accessible. 

To avoid overestimating the extent of exposure, we design application-specific authentication tests based on the authentication mechanisms currently supported by each application and use them to determine whether Internet-reachable deployments permit invocation of arbitrary exposed RPCs. 
The tests are performed only for self-deployable applications whose authentication behavior can be reproduced in our controlled environment. 
We exclude standardized APIs that we fingerprint but cannot attribute to a specific implementation, including \name{gNMI}, \name{gNOI}, \name{Barefoot Runtime Interface}, and \name{Envoy's Data Plane API}. 

In contrast, we retain \name{SONiC} endpoints because their reflected API surface provides a distinct fingerprint that allows us to attribute them to a specific \name{gNMI}/\name{gNOI} implementation. We also exclude \name{Coralogix}, an observability platform that is not self-deployable, as we cannot independently establish the expected behavior of an authentication probe for it.

\subsubsection{Reference Authentication Modes}

We review the documentation of the 14 applications in our authentication analysis to identify their supported authentication mechanisms and documented defaults, which are summarized in Table~\ref{auth_characteristics_table} in the Appendix. Among these,
two support only mTLS-based client authentication, three support
both mTLS and application-layer credentials, eight support only
application-layer credentials (e.g., tokens), and one provides no native client
authentication mechanism.
For applications with application-layer authentication, we select a low-impact RPC that distinguishes protected from unprotected configurations. For most applications with application-layer authentication, clients authenticate by presenting bearer tokens, although the mechanisms used to issue and validate these tokens vary across applications (e.g., pre-shared tokens, JWTs, and OIDC-based identity providers).

For applications relying on mTLS or external access controls, or whose authentication protects Server Reflection, we use unauthenticated access to Server Reflection as the test signal.

\PP{Controlled Environment Validation.}
For applications supporting application-layer authentication, we reproduce their deployments in a controlled environment following the documented Docker or Docker Compose procedures. Specifically, we deploy \name{Temporal}, \name{Redpanda Console}, \name{Apache RocketMQ}, \name{OpenFGA}, \name{Bytebase}, \name{SpiceDB}, \name{Discopanel}, \name{Argo CD}, and \name{ZITADEL}. We build \name{SONiC} from source and configure it according to the project documentation~\cite{sonic-gnmi}. If authentication is disabled by default, we enable a supported mechanism; where it is enabled by default, we disable it if allowed. This provides reference deployments with and without application-layer authentication.

We invoke candidate RPCs against both configurations and retain methods that clearly distinguish them: the RPC must succeed without credentials in the unauthenticated configuration and be rejected without credentials when authentication is enabled. We validate this behavior using the application versions available at the time of our experiments and use the controlled deployments as reference points. For each application-specific probe, we further verify that the selected low-impact RPC is governed by the same authentication mechanism as the protected RPCs. 
Although some applications exempt particular RPCs from authentication, generally all protected RPCs
across all services pass through the same check on the applications we tested.\footnote{ZITADEL uses separate checks
for its System and Admin/Management services. Our probe targets
the latter.} Therefore, successful invocation of the selected, non-exempt RPC without
credentials provides evidence that the application's
native authentication mechanism is not enforced.

We further restrict candidate methods to read-only operations that do not modify application state. Among these, we prioritize RPCs that return limited configuration metadata, such as version or status information. 

Examples include \name{Temporal}'s \code{WorkflowService/GetClusterInfo}, which returns the server version and supported clients; and \name{Apache RocketMQ}'s \code{MessagingService/Heartbeat} RPC. Selected RPCs can be found in Table~\ref{auth_characteristics_table} in Appendix.
For \name{ChirpStack}, we use the read-only \code{api.InternalService/GetVersion} RPC without reproducing the deployment, as the authorization explicitly precedes version retrieval in the source code~\cite{chirpstack-getversion-source}.

\PP{Server Reflection Based Tests.} As mTLS is enforced during the TLS handshake, successfully accessing Server Reflection without presenting a client certificate suggests that mTLS client authentication is not required on the observed endpoint.
We therefore do not issue an additional application-specific RPC for the applications that provide mTLS as the only authentication feature (i.e., \name{Riva} and \name{Cilium}). We similarly use Server Reflection for \name{Thanos}; its gRPC API does not provide native application-layer authentication and relies on external components such as a reverse proxy \cite{thanos_reverse_proxy}. For \name{Argo CD} and \name{OpenFGA}, our controlled deployments show that their configured authentication mechanisms also protect Server Reflection. We therefore use successful unauthenticated Reflection as the authentication test signal. 

Note that deployments in the wild may differ from our reference configurations (e.g., one can place additional access-control components or run different versions). 
Determining the complete access-control policy would require probing potentially sensitive RPCs; therefore, we decide to limit our probe to a single, low-impact one, without increasing the intrusiveness of our measurements.

\section{Measurement Results}

\begin{figure*}[t]
    \centering
    \includegraphics[width=0.88\textwidth]{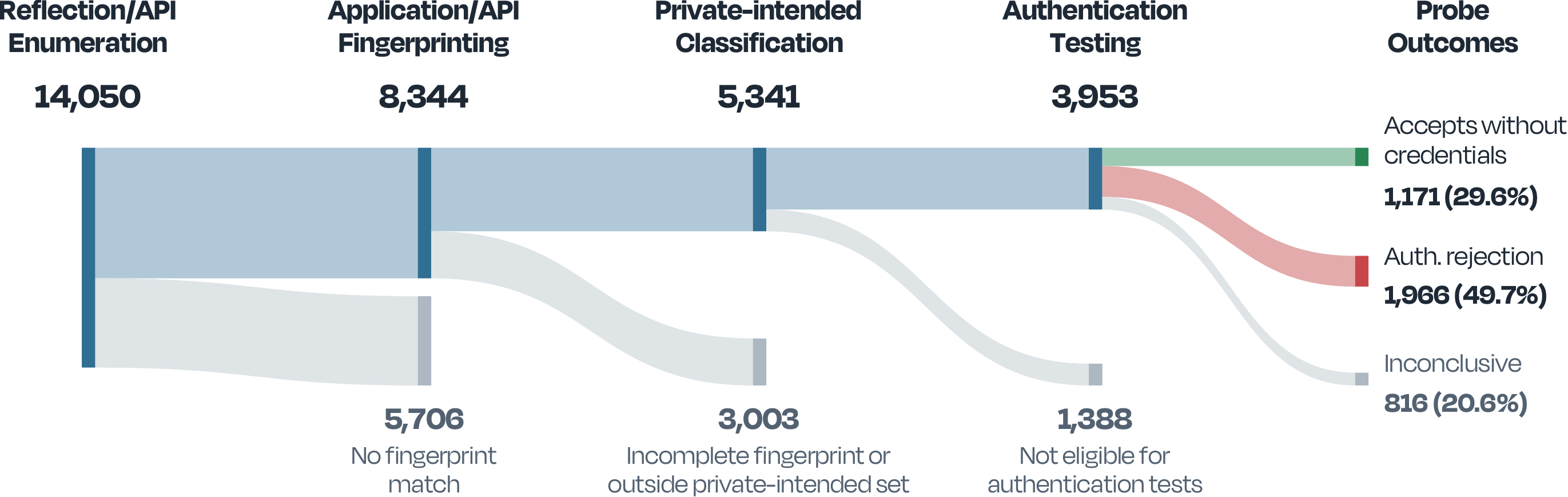}
\caption{Measurement flow from API enumeration to authentication
testing. Our primary IPv4 scan identifies 1,161,860 gRPC endpoints, of which 14,050 support application API enumeration via Server
Reflection and form the starting population
shown in the Figure. Counts
represent unique IP--port pairs.}
    \label{fig:measurement-flow}
\end{figure*}

\begin{table}[t]
\centering
\small
\renewcommand{\arraystretch}{1.1}
\begin{tabular}{rrrr}
\toprule
\multirow{2}{*}{\textbf{Port}} & \multirow{2}{*}{\textbf{TCP-responsive}} & \textbf{Exhibit gRPC} & \multirow{2}{*}{\textbf{gRPC Yield}} \\
 &   & \textbf{Semantics} &   \\
\midrule
80    & 47,968,484 & 539,623 & 1.12\% \\
\rowcolor[HTML]{E0E0E0}443   & 51,719,989 & 532,806 & 1.03\% \\
50052 &  2,673,582 &  30,079 & 1.13\% \\
\rowcolor[HTML]{E0E0E0}50051 &  2,801,725 &  27,513 & 0.98\% \\
8443  & 10,639,346 &  11,959 & 0.11\% \\
\rowcolor[HTML]{E0E0E0}8080  &  9,050,241 &  11,419 & 0.13\% \\
8081  &  4,925,929 &   4,842 & 0.10\% \\
\rowcolor[HTML]{E0E0E0}9090  &  3,414,529 &   3,619 & 0.11\% \\
\bottomrule
\end{tabular}
\caption{Overview of Internet-wide port scans and identified gRPC endpoints.}
\label{tab:scan-overview}
\end{table}

Table~\ref{tab:scan-overview} presents Internet-reachable hosts across the eight ports identified by our ZMap scans.
We identified 1,161,860 unique endpoints (i.e., IP–port pairs) corresponding to 1,065,309 unique IPv4 addresses that exhibited valid gRPC protocol semantics, as described in Section~\ref{gRPC_validation}.

The distribution of discovered gRPC endpoints across the scanned ports is also presented.
Ports 50051 and 50052, which are commonly associated with gRPC, account for only 4.96\% of the observed endpoints. In contrast, the general-purpose HTTP(S) ports 80 and 443 account for 92.3\% of the observed population. These results demonstrate that restricting Internet-wide gRPC discovery to conventional gRPC ports would miss the vast majority of Internet-reachable gRPC endpoints.

\begin{figure}[t]
    \centering

    \includegraphics[
        width=\columnwidth
    ]{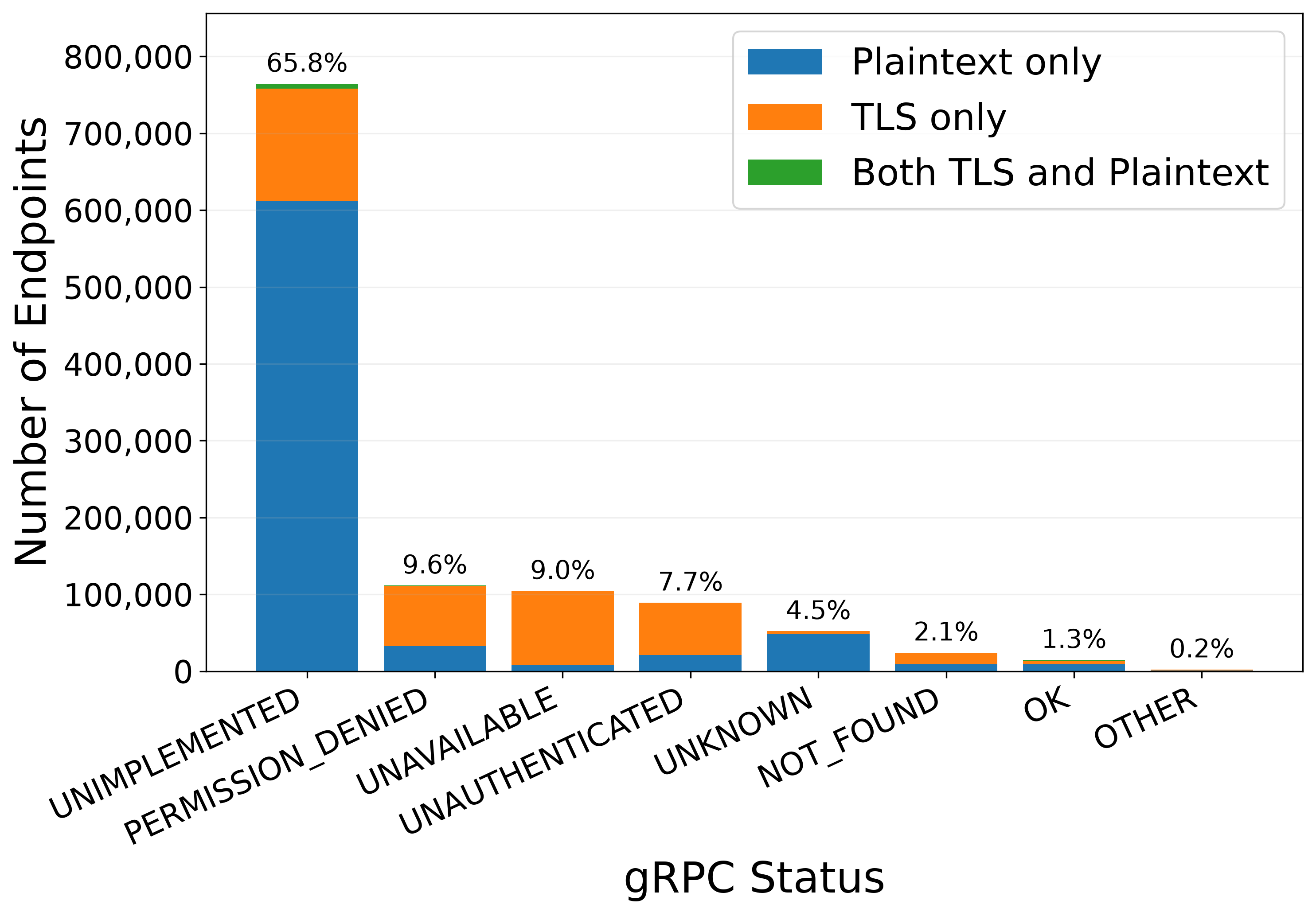}

\caption{
    Distribution of gRPC status codes by transport mode.
    Bars show unique IP--port pairs returning each status, partitioned
    into plaintext-only, TLS-only, and dual-transport endpoints.
    Dual-transport denotes the same IP--port pair returning the same gRPC status over both plaintext and TLS. Percentages above the bars
    indicate the fraction of all observed gRPC IP--port pairs returning
    each status.
}
    \label{fig:grpc-status-transport}
\end{figure}

Figure~\ref{fig:grpc-status-transport} depicts the gRPC
status codes observed during discovery. \texttt{UNIMPLEMENTED} was by far the
most common status, returned by 764,510 endpoints, indicating gRPC-speaking endpoints for which the probed Server Reflection service is unavailable. Authentication and authorization-related responses were also common: 111,555 and 89,261 endpoints returned  \texttt{PERMISSION\_DENIED} and \texttt{UNAUTHENTICATED}, respectively. 
Across all identified gRPC endpoints, \textbf{64.5\% (749,280) were observed over plaintext} and 421,875 over TLS, with 9,295 supporting both transport modes on the same IP--port pair. 
Authentication-related status codes are disproportionately observed over TLS.  
\texttt{UNAUTHENTICATED}
and \texttt{PERMISSION\_DENIED} accounted for 34.85\%
of TLS observations compared with 7.21\% of plaintext observations. Thus, TLS
endpoints were substantially more likely to restrict access to our discovery
RPC, suggesting that transport encryption tends to co-occur with more
restrictive access-control configurations. We find that 13.48\% of TLS-enabled endpoints use self-signed certificates. While these provide encryption, they require explicit client trust, consistent with deployments intended for internal or privately managed environments.

14,680 endpoints returned
\msg{OK}, indicating successful invocation of Server Reflection. 
They form the population for which we can enumerate the exposed services and RPCs, and perform reflection-based application fingerprinting.

\subsection{Fingerprinting Results} 
\label{subsec:fingerprinting}
Among the 14,680 endpoints returning \msg{OK} to our Server Reflection
probe, 14,050 listed at least one application service after excluding
generic gRPC Health and Server Reflection services. 
Figure~\ref{fig:measurement-flow} starts with this population and shows how it narrows
through fingerprinting, private-intended application selection,
and application-specific authentication testing.

We successfully
associated at least one exposed service with a product fingerprint for
8,344 (59.39\%) of these endpoints. Overall, 6,776 endpoints (48.22\%) had at least
80\% of their exposed services matched to our fingerprint database, including
5,557 (39.55\%) for which the entire exposed API surface was matched. These
results illustrate substantial coverage of the reflected API surfaces
observed in the wild. The remaining unmatched services likely include
proprietary or deployment-specific backend APIs whose Protocol Buffer
definitions are not available in the public repositories represented by our
fingerprint database.

We identify 19 applications and APIs, spanning 5,341 endpoints, whose functionality is private-intended (according to the criteria from Section~\ref{private-intended-deployment}).
This group of applications and APIs is the subject of our analysis in the next two subsections (Sections~\ref{app_and_api_families} and~\ref{method_capabilities}).
Specifically, we provide an overview of the types of APIs and applications we find in the wild, aiming to categorize the different functionalities for which practitioners deploy gRPC setups.
Further, Section~\ref{sec:results:auth} dives deeper into the non-authenticated endpoints and studies which of these lack authentication.

\begin{table}[t]
\centering
\scriptsize
\renewcommand{\arraystretch}{1.1}
\setlength{\tabcolsep}{4pt}
\resizebox{0.95\columnwidth}{!}{%
\begin{tabular}{l r c l}
\toprule
\textbf{Category} & \textbf{Endpoints} & \textbf{A / S / M} & \textbf{Examples} \\
\midrule
\makecell[l]{Network/\\device ma-\\nagement} & 2,858 & 6 / 97 / 413 & \makecell[l]{\texttt{ChirpStack},\\ \texttt{gNMI}} \\
\cmidrule[0.15pt]{1-4}
\makecell[l]{Messaging/\\data plane} & 1,832 & 3 / 54 / 44 & \makecell[l]{\texttt{Apache}\\ \texttt{RocketMQ},\\ \texttt{Envoy Data} \\ \texttt{Plane API}} \\
\cmidrule[0.15pt]{1-4}
\makecell[l]{Identity and \\access man-\\agement} & 465 & 3 / 48 / 1,008 & \makecell[l]{\texttt{ZITADEL},\\ \texttt{Authzed} \\ \texttt{SpiceDB}} \\
\cmidrule[0.15pt]{1-4}

\makecell[l]{File/package/\\OS manage-\\ment} & 338 & 3 / 95 / 303 & \makecell[l]{\texttt{SONiC},\\ \texttt{gNOI}} \\
\cmidrule[0.15pt]{1-4}

Observability & 92 & 3 / 303 / 389 & \makecell[l]{\texttt{Coralogix},\\ \texttt{Cilium}} \\
\cmidrule[0.15pt]{1-4}

\makecell[l]{Workflow\\orchestration} & 56 & 3 / 53 / 436 & \makecell[l]{\texttt{Argo CD},\\ \texttt{Bytebase}} \\
\cmidrule[0.15pt]{1-4}

AI inference & 45 & 1 / 4 / 19 & \texttt{NVIDIA Riva} \\
\cmidrule[0.15pt]{1-4}
\makecell[l]{Application/\\datastore\\administration} & 21 & 2 / 47 / 306 & \makecell[l]{\texttt{Bytebase}, \\ \texttt{Discopanel}} \\
\bottomrule
\end{tabular}%
}
\caption{\textbf{Exposure categories among endpoints.}
Endpoints shows the unique IP-port combinations, A the number of applications or APIs, S the number of services, and M the number of methods.}
\label{tab:exposure-categories}
\end{table}

\begin{table*}[t]
\centering
\small
\renewcommand{\arraystretch}{1.1}
\scalebox{0.97}{%
\begin{tabular}{lrrrrrrrrr}
\toprule
 & \multicolumn{3}{c}{\textbf{Reflected API}} & \multicolumn{6}{c}{\textbf{Endpoints by functionality}} \\
\cmidrule(lr){2-4}\cmidrule(lr){5-10}
\textbf{Application/API} & \textbf{Endpoints} & \textbf{Services} & \textbf{Methods} & \textbf{Admin} & \textbf{Security} & \textbf{Read} & \textbf{Write} & \textbf{Control} & \textbf{Messaging} \\
\midrule
\name{ChirpStack} & 1,891 & 11 & 206 & 1,891 & 1,891 & 1,891 & 1,891 & 1,891 & 1,891 \\
\rowcolor[HTML]{E0E0E0}
\name{gNMI} & 953 & 1 & 4 & 0 & 0 & 953 & 953 & 0 & 953 \\
\name{Apache RocketMQ} & 934 & 1 & 17 & 0 & 0 & 934 & 934 & 0 & 934 \\
\rowcolor[HTML]{E0E0E0}
\name{Envoy Data Plane API} & 691 & 10 & 23 & 0 & 548 & 548 & 0 & 0 & 0 \\
\name{ZITADEL} & 376 & 43 & 962 & 376 & 376 & 376 & 376 & 376 & 376 \\
\rowcolor[HTML]{E0E0E0}
\name{SONiC} & 334 & 81 & 174 & 73 & 3 & 331 & 331 & 73 & 331 \\
\name{Redpanda} & 207 & 43 & 4 & 207 & 207 & 207 & 207 & 0 & 0 \\
\rowcolor[HTML]{E0E0E0}
\name{Coralogix} & 74 & 295 & 383 & 74 & 74 & 74 & 74 & 74 & 74 \\
\name{Authzed SpiceDB} & 71 & 4 & 27 & 71 & 71 & 71 & 71 & 0 & 0 \\
\rowcolor[HTML]{E0E0E0}
\name{gNOI} & 70 & 7 & 40 & 70 & 0 & 18 & 70 & 70 & 0 \\
Others & 144 & 78 & 592 & 66 & 66 & 125 & 70 & 48 & 27 \\
\midrule
\textbf{Total} & \textbf{5,341} & \textbf{569} & \textbf{2,410} & \textbf{2,759} & \textbf{3,236} & \textbf{5,179} & \textbf{4,576} & \textbf{2,463} & \textbf{4,255} \\
\bottomrule
\end{tabular}%
}
\caption{\textbf{Method types exposed by the 19 private-intended applications and APIs.}
The 10 most prevalent fingerprints are shown separately and the remaining fingerprints are grouped as ``Others.''
Endpoints are unique IP-port combinations; TLS and plaintext observations of the same socket are collapsed.
Categories overlap, while the ``Total'' row is de-duplicated within each column.
These counts characterize reflected API schemas and do not imply that the corresponding methods are invokable without authentication.}
\label{tab:method-types}
\end{table*}

\subsubsection{Application and API Families}
\label{app_and_api_families}
To obtain a broader overview of the types of services exposed, we manually categorize the identified application and API fingerprints into eight families, listed in Table~\ref{tab:exposure-categories}.
Note that some products may be part of multiple families.

The publicly exposed gRPC ecosystem is primarily dominated by network and device management applications (2,858 endpoints, 53.51\%).
Messaging and data-plane products form the second-largest family, with 1,832 (34.30\%) endpoints.
We observe a small number of AI inference applications, such as \name{NVIDIA Riva}, which have recently gained popularity due to LLM-based applications.
As such, we foresee this category growing in the future.

Interestingly, we notice that the highest number of exposed methods are from the identity and access management family (1,008 methods), which is primarily dominated by \name{ZITADEL} (95.4\%).
This is because of, in part, the legacy API services we find in the wild, including \texttt{v1}, \texttt{v2}, \texttt{v2beta}, \texttt{v3alpha}.
This yields duplicate methods, such as \code{zitadel.user.v2.UserService/DeleteUser} vs. \code{zitadel.user.v2beta.UserService/DeleteUser}.

Broad administrative surfaces also occur in less prevalent families.
Application and datastore administration exposes 306 distinct methods across only 21 endpoints, while workflow orchestration exposes 436 methods across 56 endpoints.
Although these families are uncommon, their reflected interfaces can include database modification, deployment, configuration, and workflow-control operations, making them potentially consequential despite their limited prevalence.

\subsubsection{Method Capabilities} 
\label{method_capabilities}
Diving deeper, we design a set of heuristics to classify the types of methods we discover.
Specifically, we define a list of keywords that identifies the type of method in a service.
For example, the method \code{StartWorkflow} can be classified as a control message due to the keyword \keyword{start}.
We consider the following categories:
\begin{itemize}[leftmargin=0.9em, nosep]
    \item \textbf{Admin:} Administrative, internal, or system-management surface.
    Triggered by terms such as \keyword{admin}, \keyword{internal}, \keyword{unsafe}, \keyword{management}, \keyword{system}, and related terms.
    Security-sensitive services containing write/control operations are also treated as administrative control planes.
    \item \textbf{Security:} Identity, authentication, authorization, credential, or secret-management surface.
    Triggering terms are as follows: \keyword{auth}, \keyword{authentication}, \keyword{authorization}, \keyword{permission}, \keyword{policy}, \keyword{password}, \keyword{token}, \keyword{session}, \keyword{secret}, \keyword{key}, \keyword{credential}, \keyword{certificate}, \keyword{ACL}, etc.
    \item \textbf{Read:} Method that provides read access.
    Terms include \keyword{get}, \keyword{list}, \keyword{query}, \keyword{search}, \keyword{lookup}, \keyword{status}, \keyword{read}, \keyword{fetch}, etc.
    \item \textbf{Write:} Method that provides write access.
    Keywords include \keyword{create}, \keyword{update}, \keyword{delete}, \keyword{add}, \keyword{set}, \keyword{upload}, \keyword{deploy}, \keyword{commit}, etc.
    \item \textbf{Control:} The method concerns operational or lifecycle-control capabilities: 
    \keyword{start}, \keyword{stop}, \keyword{restart}, \keyword{pause}, \keyword{resume}, \keyword{run}, \keyword{execute}, \keyword{trigger}, \keyword{deploy}, \keyword{rollback}, \keyword{commit}, \keyword{reset}, \keyword{enable}, etc.
    \item \textbf{Messaging:} Messaging or event-processing surface, identified through terms such as 
    \keyword{message}, \keyword{messaging}, \keyword{topic}, \keyword{queue}, \keyword{producer}, \keyword{consumer}, \keyword{publish}, \keyword{subscribe}, \keyword{send}, \keyword{receive}, \keyword{ack}, \keyword{nack}, etc.
\end{itemize}
These categories are selected for their security sensitivity.


We split the method into their CamelCase components and match them against our set of keywords.
Note that methods can belong to multiple categories, and our list may not be exhaustive, meaning that more terms can potentially map methods to one of the categories.
Similarly, not all functions can be mapped to these categories. 
However, given our focus on private-intended applications and security-sensitive keywords, we successfully classify 2,372 (98.4\%) of the 2,410 methods into at least one category.
We provide our mapping logic and keywords in our artifacts.

Across the selected API surface, we observe 569 distinct services and 2,410 syntactically distinct service-method pairs.
Table~\ref{tab:method-types} reports how many endpoints advertise at least one method in each capability category. 
Each method is counted independently (i.e., an endpoint advertising a read RPC and a write RPC is counted in both the Read and Write columns).
Note that while this illustrates the types of functionalities discovered endpoints expose, it does not necessarily mean that those methods are callable without authentication.
In Section~\ref{sec:results:auth}, however, we do show that 30\% are exposed without authentication.

Notably, we identify read-related methods on 5,179 endpoints and write-related methods on 4,576 endpoints.
Administrative, security-related, and operational-control functionalities, which often have severe security consequences, are observed on 2,759, 3,236, and 2,463 endpoints, respectively.
Messaging functionality are observed on 4,255 endpoints.

We find a few real-world cases. Specifically, \code{bytebase.v1.SQLService/AdminExecute} executes SQL queries in ``Admin Mode~\cite{bytebase-sqladmin}.''
\name{Bytebase} documentation describes Admin Mode as permitting arbitrary statements, given full control over the database~\cite{bytebase-admin-mode}.
For \name{Redpanda}, we find the `\code{redpanda.api.data\-plane.v1alpha1.User\-Service/Update\-User}' method on 207 endpoints.
\name{Redpanda} documents this operation as updating an existing user's credentials, including the password and SASL mechanism~\cite{redpanda-update-user}.
A successful unauthorized credential replacement could allow a caller to authenticate as the affected principal and exercise its existing permissions.
The reflected service also exposes \code{CreateUser}, \code{DeleteUser}, and \code{ListUsers}, providing account provisioning, deletion, and enumeration capabilities.
In \name{Temporal}, we found the \code{temporal.server.api.admin\-service.v1.Admin\-Service/Delete\-Workflow\-Execution} method exposed, allowing users to force-delete records and workflow history~\cite{temporal-delete}.


\subsection{Unmatched Endpoints}
Recall that 5,557 endpoints are fully fingerprinted; of the remainder, 2,787 are partially matched and 5,706 has no fingerprint coverage. 
Partial matches include 1,775 additional endpoints exposing \name{gNMI} or related network-management interfaces for which our fingerprints cover only part of the reflected API surface, and 712 exposing shared Cosmos APIs; together, these account for 89.2\% of this group.

These surfaces can nevertheless be security-sensitive: the \code{gnmi.gNMI/Set} method can delete, replace, or update device configuration~\cite{gnmi-spec}, while 46 partial \name{Temporal} candidates expose internal \code{AdminService} methods such as \code{DeleteWorkflowExecution} and \code{RemoveRemoteCluster}.
The unmatched group contains 7,663 distinct application-service names and 43,205 service-method pairs, including previously uncatalogued infrastructure and security-control interfaces.
Examples include \code{GenerateApiToken}, \code{PutWasm}, \code{FlushCache}, \code{AddmTLSCA}, and \code{KillProcessOnHostsWithTag}, which indicate potential credential creation, code deployment, destructive datastore operations, trust-anchor modification, and remote process control.

Note that the reflected schemas only suggest potential consequences of access, but not whether the observed deployments permit credential-free invocation, which we partially address in Section~\ref{sec:results:auth}.

\subsection{Application-Specific Authentication Test}\label{sec:results:auth}

\begin{figure*}[t]
    \centering
    \includegraphics[
        width=1\textwidth
    ]{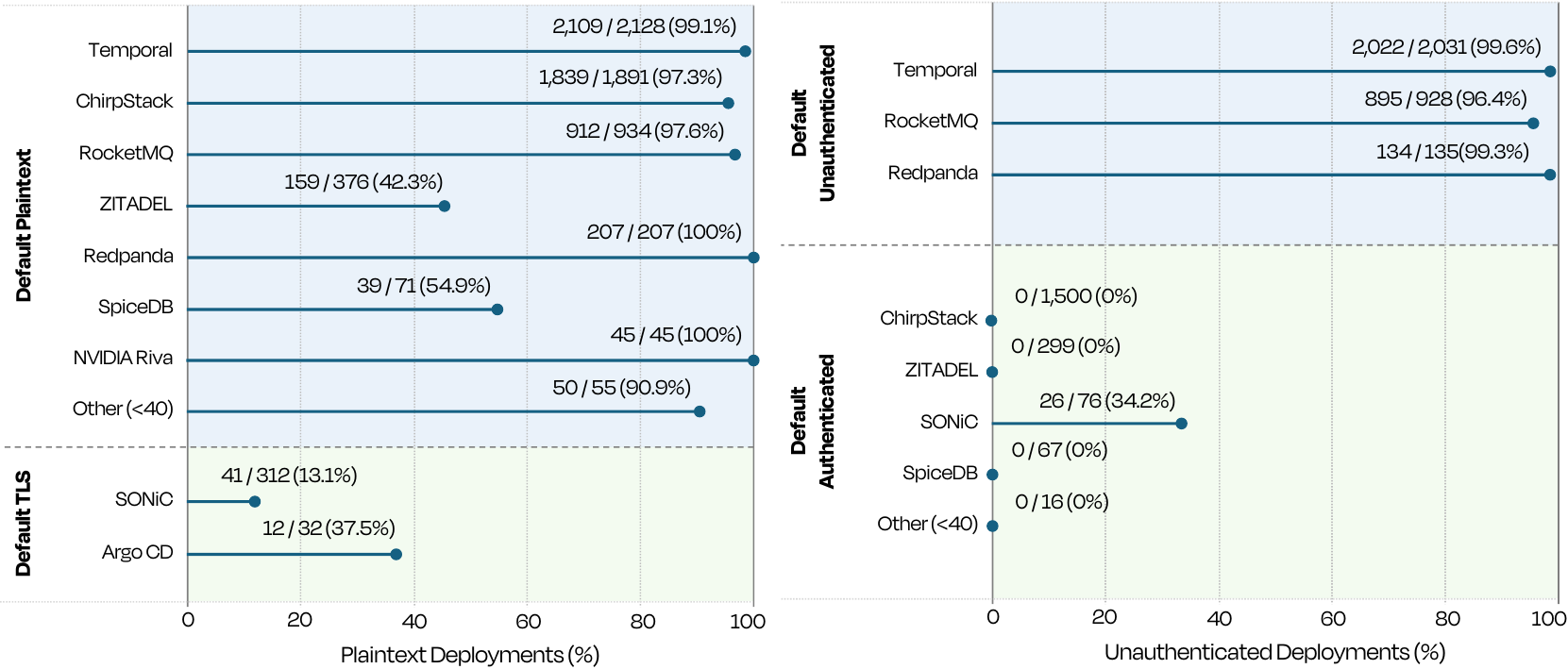}
    \caption{Comparison of documented security defaults with observed transport and authentication behavior across fingerprinted application deployments. Numbers indicate the affected and total endpoints for each application.}
    \label{fig:defaults}
\end{figure*}
To understand the security implications of the exposed private-intended fingerprinted applications without authentication, we evaluate these endpoints using the application-specific authentication tests described in Section~\ref{app_specific_auth_verification}.

\PP{Target Endpoints.}
We exclude 619 endpoints exposing \name{gNMI} or \name{gNOI}, which could not be attributed to a specific implementation; 691 matching \name{Envoy's Data Plane API}; 74 \name{Coralogix} deployments; and 4 exposing \name{Barefoot Runtime Interface}. After these exclusions, our authentication analysis comprises 3,953 endpoints (3,684 unique IPs) spanning 14 applications, dominated by \name{ChirpStack} (1,891), \name{Apache RocketMQ} (934), \name{ZITADEL} (376), \name{SONiC} (312), and \name{Redpanda Console} (207).

\PP{Results.}
Responses are classified into 3 outcomes: (1) successful unauthenticated invocation, (2) explicit authentication or authorization rejection based on behavior established in our controlled deployments, and (3) inconclusive failure: transport failures, timeouts, or unavailability of tested RPC. 

\textbf{Of the 3,953 evaluated endpoints, 1,171 (29.6\%) allow successful invocation of the application-specific test RPC without credentials, whereas the same request is rejected in the corresponding secured reference deployment.}

Further, 1,966 endpoints (49.7\%) return responses consistent with authentication-enabled deployments, while 816 (20.6\%) produce inconclusive results. Focusing on the analysis of the 3,137 endpoints with conclusive outcomes, 37.3\% permit unauthenticated invocation.
The largest numbers of unauthenticated deployments correspond to \name{Apache RocketMQ} (895 endpoints), \name{Redpanda Console} (134), \name{NVIDIA Riva} (45), and \name{SONiC} (26), exposing functionality ranging from messaging and AI inference to network-device management. Additionally, 198 endpoints exposed at least one method classified as administrative; 174 as security-related; 1,152 as read; 1,097 as write; 46 as control; and 923 as messaging.

Notably, 83.8\% of the evaluated deployments are also reachable over plaintext, including nearly all \name{ChirpStack} (97.3\%), \name{RocketMQ} (97.6\%), and \name{Redpanda Console} (100\%) deployments. \textbf{Thus, Internet exposure frequently extends beyond service reachability to unauthenticated application functionality, often without transport encryption.}

To assess whether targeted scans of application-specific ports reveal additional deployments, we subsequently scanned \name{Temporal}'s default gRPC port 7233 and the IANA-assigned \name{gNMI}/\name{gNOI} port 9339. This identified 2,122 additional \name{Temporal} endpoints, of which 2,021 did not enforce client authentication, and 188 \name{gNMI} endpoints whose full reflected API surfaces matched our fingerprints. 
These targeted populations are mostly reachable over plaintext: 99.1\% of \name{Temporal} and 87.2\% of \name{gNMI} endpoints, despite the official \name{gNMI} specification requiring encrypted transport~\cite{openconfig-gnmi-spec}. The results suggest that the exposure observed in our initial scan is \emph{not limited} to general-purpose ports and persists on ports conventionally associated with the corresponding applications and APIs.

\subsubsection{Security Defaults versus Real-World Exposure}

We examine whether transport and authentication configurations observed in the wild align with the documented defaults of the corresponding applications. Figure~\ref{fig:defaults} groups applications by their default transport mode (plaintext or TLS) and whether application-layer authentication is optional or enabled by default. For each application, we report the fraction of fingerprinted deployments reachable over plaintext and, the fraction permitting unauthenticated invocation of our application-specific test probe. We exclude inconclusive authentication test results from authentication-defaults comparison, as well as the applications for which successful Server Reflection itself serves as the authentication test from the authentication-default comparison. As our fingerprinted population is conditioned on successful Reflection, including these applications would classify every observed endpoint as unauthenticated by construction and introduce selection bias.

\PP{Transport.}
We observe a strong correspondence between application transport defaults and real-world Internet-reachable deployments. Applications that use plaintext by default overwhelmingly remain reachable over plaintext, despite frequently providing native support for encrypted transport.
For example, 97\% of \name{ChirpStack} and all \name{Redpanda Console} deployments are reachable over plaintext. Additionally, 873 \name{Apache RocketMQ} deployments are exposed over both plaintext and TLS, consistent with \name{Apache RocketMQ}'s permissive TLS mode. Such dual-transport configurations may give operators the impression that encrypted transport is enabled while still leaving a plaintext access path exposed. 
A similar conflict appears in applications such as \name{ChirpStack} and \name{SpiceDB}, which require application-layer authentication but default to plaintext transport, meaning credentials may still be transmitted without transport-layer confidentiality. 
Note that such partial, incomplete configuration can create a false sense of security among operators. 
In contrast, applications that enable TLS by default exhibit substantially lower plaintext exposure although plaintext deployments remain present even among this group, indicating that operators may disable or terminate TLS elsewhere in the deployment.

\PP{Authentication.}
Authentication behavior exhibits a similar relationship. Applications that do not enable authentication by default account for a substantial fraction of deployments accepting our application-specific RPCs without credentials, whereas applications requiring authentication by default generally show stronger enforcement in the wild. 

We observe only a few exceptions among \name{SONiC} deployments. Following our disclosure of one such deployment in the wild, an operator confirmed that the intended protections had been undermined by a deployment-time configuration error, despite their attempt to retain the authentication controls.

\PP{Institutional Network Deployments.}
Insecure deployments consistent with reference default configurations are not limited to individual or small-scale operators. Using TLS certificate Subject Alternative Names (SANs) and reverse-DNS records, we identify endpoints associated with academic, government, and military namespaces, including \texttt{.edu}, \texttt{.ac.}, \texttt{.gov}, and \texttt{.gob}. Among fingerprinted deployments, we identify plaintext \name{ChirpStack} instances associated with government institutions in Brazil and Mexico, as well as several academic domains. We also identify a \name{Temporal} deployment associated with a Taiwanese university and an \name{OpenFGA} deployment associated with a Singaporean university; both successfully responded to our application-specific probes over plaintext without credentials. Several other organizations subsequently confirmed and remediated the reported exposures, as detailed in Section~\ref{responsible_disclosure}.

Overall, 93.38\% of endpoints in our transport-default analysis and 98.6\% of endpoints in our authentication-default analysis exhibit behavior consistent with their applications’ documented defaults. 
As shown in \autoref{fig:defaults}, documented defaults are reflected in evaluated real-world gRPC deployments. Many applications that default to plaintext transport or optional authentication document these configurations for deployment within restricted or trusted networks. Once such services become Internet-reachable, the surrounding network can no longer provide the assumed security boundary.

\subsection{Fingerprinting and Exposure Validation without Server Reflection}
\label{etcd_case_study}

Clients can use available Protocol Buffer definitions
to construct well-formed gRPC requests even when Server Reflection
is unavailable.\footnote{Many widely deployed gRPC applications expose well-documented RPC interfaces whose Protocol Buffer definitions are publicly available.}

\PP{Case Study: etcd.} We demonstrate this using \name{etcd}, which exposes a gRPC client API on its default client port 2379, including the \code{etcdserverpb.KV} service. Although \name{etcd} supports username/password authentication with role-based access control (RBAC), as well as mutual TLS, authentication is disabled by default and must be explicitly enabled by the operator.

To distinguish deployments with and without authentication, we evaluated \name{etcd} RPC behavior in a controlled environment and identified \code{etcdserverpb.KV/Range} as a suitable probe. 
With authentication enabled, unauthenticated requests are rejected with \code{grpc-code: INVALID\_ARGUMENT} and \code{grpc-message:\  "user\ name\ required"}. To avoid retrieving application data, our probe queried a randomly generated, non-existent key (e.g., \code{doesnotexist{\color{gray}5gLf2o9}}).

We scanned Internet-reachable hosts on port 2379 and first issued a standardized Server Reflection request to identify endpoints exhibiting gRPC protocol semantics. Although the application-specific \code{KV/Range} request could have been sent directly to all hosts on port 2379, we retained this initial protocol-identification step to narrow the target space to gRPC endpoints. Since \name{etcd} does not enable Server Reflection, endpoints identified as gRPC were subsequently probed directly using \code{KV/Range} and the publicly available \name{etcd} Protocol Buffer definitions.

Of 1,060 endpoints showing gRPC semantics, 833 endpoints returned \msg{grpc-status: OK}, simultaneously confirming \name{etcd} and behavior consistent with an unauthenticated deployment. Another 192 endpoints returned \msg{INVALID\_ARGUMENT} with \msg{"user name required"}, consistent with authentication being enabled; the remainder returned other status codes or transport errors. None of the successful probes returned application data. Thus, the successful \code{KV/Range} responses simultaneously confirmed
the identity of the deployed product and demonstrated that
the corresponding deployments were operationally open to
unauthenticated clients. We responsibly disclosed the affected deployments as described in Section~\ref{responsible_disclosure}.

\PP{Reflection-independent Probing.} Identifying low-impact RPCs for each application and testing them against reflection-disabled endpoints using available Protocol Buffer definitions could extend our study and uncover additional endpoints.
However, finding the relevant definitions and identifying suitable low-impact RPCs require application-specific analysis, making the process difficult to scale. In addition, this fingerprinting approach requires probing each endpoint with RPC requests specific to different candidate applications. Although individual probes may be low-impact, their cumulative load on the systems being measured raises ethical concerns. Thus, such an extension would need to account for these practical and ethical challenges.
\subsection{Case Study: Impact of Unauthenticated Temporal Access}

We examine the impact of unauthenticated access to \name{Temporal} Server, which we select due to its substantial appearance in our measurements, its insecure unauthenticated default configuration, and its often-privileged role in orchestrating operations across backend systems.
In this case study, in a controlled deployment, we demonstrate that an unauthenticated client can start executions of existing workflows with attacker-controlled inputs. Legitimate Temporal \textit{Workers} then process these executions through the application's normal execution path, potentially affecting downstream services that are not Internet-accessible.

\name{Temporal} orchestrates \textit{Workflows} (i.e., sequences of operations implementing a business process), which schedule discrete operations called \textit{Activities}. Activities are executed by application \textit{Workers} (i.e, processes that execute application-defined code) running within the target organization's infrastructure and may interact with internal APIs, databases, and microservices. Consequently, unauthorized access to the orchestration plane can affect systems beyond the exposed \name{Temporal} service itself.

\PP{Scenario.}
To demonstrate this risk, we consider the money-transfer workflow from \name{Temporal}'s official learning materials~\cite{temporal-money-transfer}.  In a typical deployment, the \keyword{TransferMoney} Workflow is associated with a Task Queue continuously polled by legitimate Workers. The Workflow accepts a source account, destination account, transfer amount, and transaction reference, and then executes a \keyword{Withdraw} Activity followed by a \keyword{Deposit} Activity.

\begin{figure}[t]
    \centering
    \includegraphics[width=1\columnwidth]{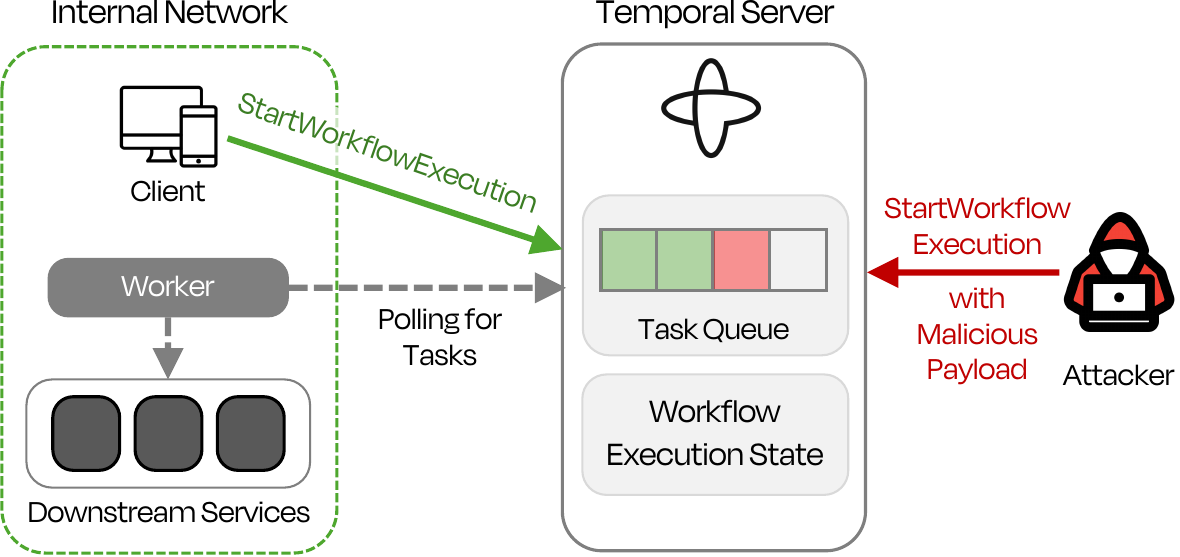}
    \caption{Unauthenticated Workflow execution through an exposed Temporal Server. An attacker starts an existing Workflow with attacker-controlled inputs; a legitimate internal Worker subsequently executes its Activities against downstream services.}
    \label{fig:temporal}
\end{figure}

Figure~\ref{fig:temporal} illustrates this architecture. When a client starts the Workflow Execution through \name{Temporal}'s gRPC API, the \name{Temporal} Server creates the execution and makes the corresponding tasks available through the Task Queue. A legitimate Worker polls this queue, retrieves the tasks, and executes the Workflow and its Activities within the application environment~\cite{temporal-architecture}. Activities can therefore use the Worker's existing connectivity and credentials to interact with internal payment services, databases, or other microservices, even when those systems are not themselves Internet-accessible.

\PP{Unauthenticated Access.}
In our controlled deployment including a Temporal server and a client running on separate remote hosts, we enumerated existing Workflow Executions and retrieved their execution histories, from which we recovered the Workflow type and input structure needed to initiate a new execution, without application-specific knowledge. 
We then invoked \code{StartWorkflowExecution} with attacker-selected inputs. 
In the money-transfer example, such an invocation causes the legitimate Worker to execute the existing \keyword{Withdraw} and \keyword{Deposit} Activities using the supplied parameters. Thus, an unauthorized request to the exposed \name{Temporal} Server traverses the application's normal execution path and can induce a privileged internal Worker to perform state-changing operations against downstream systems that may otherwise be inaccessible to the attacker.

\section{Responsible Disclosure}
\label{responsible_disclosure}
During the study, our measurements identified private-intended gRPC deployments that accepted application-specific probes without credentials in the wild.
Hence, we follow the procedures below to responsibly disclose the findings with the affected organization.

For each IP address exposing an insecure deployment of a fingerprinted application, we perform \texttt{whois} lookups to obtain the organization's contact email address. 
Deployments belonging to the same organization are grouped, resulting in a single notification per organization whenever possible.
We compose a disclosure email describing the purpose of our research, identifying the affected IP addresses and application, including explanations of the observed behavior and its potential security implications. We also include the specific RPC used for validation.
We requested that recipients either verify our findings or forward the disclosure to the administrator(s) responsible for the affected server.

\PP{Disclosure Effort.}
Table~\ref{tab:disclosure} summarizes our disclosure effort. In total, we identified 3,783 unique hosts across the evaluated products and sent 733 disclosure emails. 31 organizations already acknowledged our disclosures and confirmed the observed exposures, including universities, cloud and hosting providers, and commercial software and AI companies. These responses demonstrate that exposed gRPC services can occur even within established organizations and professionally managed infrastructure. While most treated the exposure as something to remediate, one operator explained that its \name{Argo CD} instance had been intentionally deployed with relaxed access controls for educational purposes.  Where remediation was reported, we revalidated the affected endpoints and confirmed that the previously observed behavior was no longer present. 
One of our \name{Temporal} disclosures also resulted in a cash bug bounty award.

\begin{table}[h]
\centering
\small
\renewcommand{\arraystretch}{1.1}
\setlength{\tabcolsep}{6pt}
\scalebox{0.95}{%
\begin{tabular}{lrrr}
\toprule
\textbf{Product} & \textbf{Hosts} & \textbf{Contacts} & \textbf{Confirmations} \\
\midrule
\name{Temporal}           & 2,021 & 323 & 15 \\
\rowcolor[HTML]{E0E0E0}
\name{Apache RocketMQ}    &   666 &  102 & 2 \\
\name{Redpanda Console}   &   134 &  45 & 1 \\
\rowcolor[HTML]{E0E0E0}
\name{SONiC}              &    26 &  14 & 1 \\
\name{etcd}               &   833 & 210 & 7 \\
\rowcolor[HTML]{E0E0E0}
\name{openFGA}            &    18  &   10  &  2  \\ 
\name{NVIDIA Riva}        &    42  &   14  &  1  \\ 
\rowcolor[HTML]{E0E0E0}
\name{ArgoCD}             &    25  &    11 & 1 \\
\name{Thanos}             &    8    &  3 &  1 \\
\rowcolor[HTML]{E0E0E0}
\name{Cilium}             &    10   &   1   &  0 \\
\midrule
\textbf{Total}     & 3,783 & 733 & 31 \\
\bottomrule
\end{tabular}%
}
\caption{Summary of responsible disclosure efforts.}
\label{tab:disclosure}

\end{table}

\section{Discussion}
\PP{Implications for Vendors Distributing Applications and Container Images.}
During our disclosure campaign, our communication with organizations operating the exposed services provided additional insights into the potential causes of the network isolation failures.
Two organizations attributed their exposures to services unintentionally binding to all network interfaces. A separate organization reported a missing firewall rule. These reports align with the findings from our controlled-deployment experiment: in the tested versions and configurations, eight of nine application containers bound to all IPv4 interfaces (\texttt{0.0.0.0}) by default. Such bindings can contribute to unintended exposure on publicly reachable hosts. Therefore, we recommend that vendors ship reference deployment configurations and container images that bind private-intended gRPC services to loopback or restricted network interfaces where appropriate. All listening interfaces and container port mappings should be clearly documented.

We also observed an association between documented security defaults and the transport and authentication behavior of Internet-reachable endpoints. For gRPC, the implications are particularly critical because exposed interfaces often provide critical control-plane functionality.
We believe documentation warnings alone are insufficient to address this: despite explicit warnings and recommendations to restrict network exposure
or configure access controls in application documentations ~\cite{rocketmq-security,etcd-transport-security,openfga-production,temporal-security-features},
our measurements identify thousands of endpoints across multiple
applications that accept the selected probes without credentials. We therefore recommend that vendors ship applications and container images with encrypted transport and authentication enabled by default, without assuming deployment on trusted networks.

We also recommend that vendors avoid conflicting security defaults,
including those observed in our study: requiring API authentication while leaving transport encryption disabled, or enabling both TLS
and plaintext listeners for compatibility. Such configurations may lead operators to overestimate the protection provided.

Finally, vendors should disable Server Reflection by default or restrict it to authenticated and authorized clients. When disabled by default, enabling it should require an explicit operator configuration change. However, as illustrated by the etcd example, disabling Server Reflection is not a substitute for enforcing authentication and authorization on application RPCs.

\PP{Implications for Developers.}
Application developers should support native client authentication and transport encryption, and consistently enforce authentication and authorization across sensitive RPCs, including legacy APIs, which are often exposed alongside up-to-date APIs (e.g., ZITADEL exposes v1, v2, v2beta, and v3alpha).
All sensitive RPCs should be covered by consistent, default-deny policies, with any intentionally unauthenticated operations clearly documented. In addition, operators should be able to customize these protections by supplying their own TLS certificates or configuring authentication policies appropriate to their
deployments.

\PP{Implications for Operators.}
Operators should inventory the gRPC APIs exposed by their
applications and enable native transport encryption and
authentication where available. When applications lack these
protections, operators should enforce them through a trusted
intermediary, such as a reverse proxy, API gateway, or service
mesh. Operators should also restrict access to intended clients
through appropriate interface bindings, firewall rules, and
container port mappings.

We also recommend that operators regularly scan their public IP
ranges for unintended service exposure and monitor configuration
drift across firewalls, proxies, container port mappings, and
orchestration platforms. Deploying services on non-standard or
application-specific ports should not be considered a security
control, as large-scale scanners can efficiently probe arbitrary
ports. More broadly, explicit authentication and authorization
should complement network restrictions, consistent with
zero-trust principles~\cite{rose2020zerotrust}.

\section{Limitations}
\label{sec:limitations}

\PP{Server Reflection.}
Our fingerprinting and authentication analyses in Sections~\ref{subsec:fingerprinting} and \ref{sec:results:auth} are limited to endpoints with accessible Server Reflection. Although protocol-level discovery can identify endpoints without accessible reflection, our main pipeline cannot fingerprint their underlying applications. 
The etcd case study presented in Section~\ref{etcd_case_study} only partially extends coverage to this population.

\PP{Application Coverage and Population.}
Our dataset covers common gRPC application categories.\footnote{Of the 49 deployable applications in the Open Awesome inventory~\cite{openawesome_grpc}, 37 are included in our fingerprint dataset or fall within its application categories.} Fingerprinted and non-fingerprinted endpoints also exhibit similar major-cloud hosting rates (87.3\% vs.\ 88.5\% on ports 80 and 443; 28.5\% vs.\ 29.5\% on other scanned ports) and share the same leading host countries. However, these observed coverage alignments do not establish comparable authentication settings. Assessing authentication enforcement in the unidentified population would require extensive application-specific testing. Therefore, our primary authentication findings characterize the identifiable population and cannot be generalized to all Internet-reachable gRPC endpoints without further evidence.

\PP{Scope of the Authentication Probes.}
Our authentication analysis uses selected low-impact
RPCs rather than testing every exposed RPC due to ethical limitations. In the examined
reference implementations, protected RPCs generally share the
same authentication check. This supports using the selected RPCs as indicators of application's native authentication enforcement. However, successful invocation does not establish that every RPC is accessible without credentials, because operators may introduce custom access controls that protect other RPCs while leaving the tested RPC accessible.

\PP{SNI/Virtual-hosting.}
Our scanner targets IPv4 addresses, omits SNI, and
sets the HTTP/2 \texttt{:authority} pseudo-header to the target \texttt{IP:port}. Therefore, shared ingresses may fail to route requests to the intended services. Consequently, we miss services requiring hostname-based routing through TLS SNI or HTTP/2 \texttt{:authority}.

\section{Related Work}

\PP{Misconfigurations and Trust-boundary Failures.}
In practice, many backend and cloud systems tend to assume deployment within trusted networks. However, configuration complexity can unintentionally expose them to the Internet. Numerous studies have examined such misconfigurations and their security consequences~\cite{rahman2023kubernetes, karl2022nokeys, spahn2023container,choi2024containers, mladenov2025ics, continella2018bucket, pletinckx2025proxy}. 

Specifically, Rahman et al.~\cite{rahman2023kubernetes} found that security misconfigurations are common in Kubernetes manifests and more likely in larger configuration artifacts. Internet-wide studies have documented related exposures across administrative endpoints~\cite{karl2022nokeys}, container and orchestration platforms~\cite{spahn2023container,choi2024containers}, industrial-control systems~\cite{mladenov2025ics}, and cloud-storage services~\cite{continella2018bucket}. Pletinckx et al.~\cite{pletinckx2025proxy} showed how misplaced trust in PROXY Protocol metadata can extend network-based trust to external clients. When the intended trust boundary fails, functionality, sensitive data, and credentials may become accessible without authentication.

\PP{Insecure Defaults.}
Prior work has linked various security failures to insecure defaults and operator-dependent hardening~\cite{karl2022nokeys,ye2025exposed}. In particular, Ruohonen et al. identify deny-by-default and safe fallback behavior as important security-design principles~\cite{ruohonen2025defaults}. Nevertheless, many systems often leave TLS, authentication, and access control optional. Configuration complexity can also produce weak TLS deployments even among knowledgeable operators~\cite{krombholz2017https}, while insecure default configurations, confusing interfaces, time pressure, and compatibility concerns create barriers to hardening~\cite{dietrich2018operators,stoeckle2023hardening}.

Internet-wide measurements associate such defaults with missing authentication~\cite{karl2022nokeys}. We examine whether these patterns persist in the gRPC ecosystem, where APIs frequently expose critical control-plane functionality.

\PP{API Security and gRPC.}
API-security research has primarily examined implementation vulnerabilities in known REST APIs. RESTler introduced specification-guided stateful fuzzing~\cite{atlidakis2019restler}; subsequent work added security-property checkers~\cite{atlidakis2020checking}, data-driven request generation~\cite{lyu2023miner}, and vulnerability-oriented testing~\cite{du2024voapi2}. 

In contrast, our work studies deployment-level API security through Internet-wide gRPC discovery, application fingerprinting, functionality enumeration, and API-aware authentication probes. 
\section{Conclusion}

We presented the first Internet-scale security measurement study of gRPC deployments in the wild.
Our analysis reveals 1,161,860 publicly reachable gRPC endpoints, 64.5\% of which operate over plaintext, vulnerable to MiTM attacks.
We enumerated the APIs of 14,050 of these endpoints using
Server Reflection and matched at least one reflected service to a
known application or API fingerprint on 8,344 of these
endpoints, including critical network and device management, identity
and access management, workflow orchestration and AI inference systems. We further assessed authentication enforcement on
3,953 fingerprinted endpoints across 14 private-intended applications
using selected, low-impact probes. Within this subset, 83.8\% are
reachable over plaintext, and 1,171 (29.6\%) accept the selected
authentication probe without credentials.

We also find that the documentation of most gRPC applications recommends encryption and authentication, but these features are not enabled in their default configurations and in deployments in the wild.
Our study sheds light on how insecure defaults can expose a large surface of infrastructure controls, despite the critical nature of gRPC applications.

\section*{Acknowledgments}
The authors thank the anonymous reviewers for their insightful and constructive feedback, and the shepherd for their guidance in refining the paper throughout the revision process. 
The authors gratefully acknowledge the support
of NSF CAREER Award
(2427783) and the Ministry of Trade, Industry \& Energy of the Republic of Korea, via the Industrial Technology Innovation Program (RS-2024-00443436, Development of Integrated Cybersecurity Technology and Evaluation Framework for Bi-directional Charging Systems in Response to Global Regulations). Any opinions, findings, conclusions, or recommendations expressed in this material are those of the authors and do not necessarily reflect the views of the sponsors.

\bibliographystyle{plainurl}
\bibliography{bibliography/secutiry}

\appendix

\section{Ethics}
Internet-wide active measurement can impose risk and burden on network operators and therefore requires careful safeguards. We designed our study to minimize operational impact, provide transparency, and offer clear opt-out mechanisms, in accordance with established best practices for Internet-wide scanning~\cite{bailey2012menlo, durumeric2013zmap}. 

In initial port scan, we use ZMap, which emits a recognizable probe fingerprint (e.g., a fixed IP ID of 54321), making our traffic straightforward for administrators to identify and filter if desired. Our application-layer measurements are designed to minimize operational impact and avoid collecting application data. During service discovery, we restrict probing with ZGrab to standardized \texttt{ServerReflection/ServerReflectionInfo} requests, such as service listing and descriptor retrieval, and use the returned metadata only to characterize exposed API surfaces. For application-specific authentication tests, we similarly select low-impact, read-only RPCs that do not create, modify, or delete application state, prioritizing methods that return limited metadata such as version, status, or cluster information. We validate these probes in controlled deployments before Internet-wide use and, where an RPC could return application data, construct requests specifically to avoid retrieving it; for example, our etcd probe queries a randomly generated, non-existent key.

We provide multiple channels for operator notification and opt-out:
\begin{itemize}
    \item  All scanning hosts are clearly attributable via descriptive reverse-DNS hostnames, and each hostname resolves back to the scanner IP. Each scanning hostname also publishes a DNS TXT record containing contact information and a pointer to our project webpage.
    \item  Each scanner serves an HTTP(S) page describing the study and providing a monitored email address for opt-out requests.
    \item Where we use application-layer requests (e.g., ZGrab and grpcurl), we include explicit identification such as a custom User-Agent string with a brief study description, a contact email address, and a link to the opt-out page.
\end{itemize}

Finally, we continually evaluate the utility of our research against the potential harm it may cause. When we identify configurations that may pose security risks, we make reasonable efforts to notify affected parties and follow a responsible disclosure process explained in Section~\ref{responsible_disclosure}.
\section{Open Science}

Our fingerprinting pipeline and analysis scripts are available at \url{https://github.com/smgtkn/gRPC-Study}. Our modified version of ZGrab, which includes a gRPC module for sending server reflection requests, is available at \url{https://github.com/smgtkn/zgrab2}. Both are also archived at \url{https://zenodo.org/records/25072536}.

\begin{table*}[t]
\centering
\caption{Authentication characteristics of Internet-exposed gRPC applications intended for private deployment.}
\label{auth_characteristics_table}
\footnotesize 
\begin{tabularx}{\textwidth}{@{} 
    l
    >{\raggedright\arraybackslash}p{2.3cm}
    >{\raggedright\arraybackslash}p{1.9cm}
    >{\raggedright\arraybackslash}p{2.6cm}
    l
    @{}}
\toprule
\textbf{Application} &
\textbf{Auth Mechanism(s)} &
\textbf{Default Auth} &
\textbf{Default Transport Mode} &
\textbf{Read-only RPC Used} \\
\midrule

Temporal &
mTLS, Bearer token (OIDC)  &
Not default/optional &
Plaintext & 
WorkflowService/GetClusterInfo 
 \\
\addlinespace

Redpanda Console &
 mTLS, Bearer token&
Not default for free/Default for enterprise/Optional &
Plaintext & 
ClusterStatusService/GetConsoleInfo 
\\
\addlinespace

Apache RocketMQ & 
ACL (AccessKey/SecretKey )& 
Not default/Optional &
Plaintext & 
apache.rocketmq.v2.MessagingService/Heartbeat 
\\
\addlinespace

NVIDIA Riva & 
mTLS & 
Not default/Optional& 
Plaintext & 
ServerReflection 
\\
\addlinespace

SONiC gNMI/gNOI &
Bearer Token, mTLS &
Default/Optional &
TLS & 
gnoi.system.System/Time
\\
\addlinespace

ChirpStack &
Bearer token &
Mandatory &
Plaintext & 
api.InternalService/GetVersion 

\\
\addlinespace

OpenFGA &
Bearer token& 
Not default/Optional &
Plaintext & 
ServerReflection

\\
\addlinespace

SpiceDB &
Bearer Token&
Mandatory&
Plaintext & 
authzed.api.v1.SchemaService/ReflectSchema 
 \\
\addlinespace

Discopanel &
Bearer Token &
Default/Optional&
Plaintext & 
discopanel.v1.AuthService/GetCurrentUser 
 \\
\addlinespace

Zitadel &
Bearer Token &
Default/Optional&
Plaintext & 
zitadel.admin.v1.AdminService/GetLoginPolicy
 \\
\addlinespace

Bytebase &
 Bearer Token &
 Mandatory&
Plaintext(no TLS support) 
& 
 bytebase.v1.UserService/GetCurrentUser
 \\
\addlinespace

Cilium &
 mTLS &
Not default/Optional &
Plaintext &
ServerReflection
 \\
\addlinespace

ArgoCD &
Bearer  token  &
Default/Optional&
TLS & 
ServerReflection 
 \\
\addlinespace

Thanos &
 - &
Optional&
Plaintext & 
ServerReflection 
 \\
\addlinespace

etcd &
mTLS, Bearer token  &
Not default/ Optional&
Plaintext & 
etcdserverpb.KV/Range with non-existent key 
\\
\addlinespace
\bottomrule
\end{tabularx}
\end{table*}

\end{document}